\documentclass[12pt]{elsarticle}

\usepackage{graphicx} 
\usepackage{xcolor} 
\usepackage{lmodern}
\usepackage{tikz}
\usepackage{graphicx}
\usepackage{amssymb}
\usepackage{amsmath}
\usepackage{amsfonts}
\usepackage{bm}
\usepackage{tgpagella}
\usepackage{subcaption}
\usepackage{multirow}
\pdfmapline{+comic < comic.ttf < csextras.enc}
\usepackage[dvipsnames]{xcolor}

\usepackage{soul}

\usepackage{mathtools}

\usepackage{url}

\usetikzlibrary{fadings,patterns}
\newsavebox{\tempbox}

\newcommand{\etal}{\textit{et al.}}

\biboptions{sort&compress}
\usepackage{setspace} 
\usepackage[T1]{fontenc}
\usepackage{graphicx}
\usepackage[section]{placeins}
\usepackage{setspace}
\usepackage{amsmath}
\usepackage{amsfonts}
\usepackage{amssymb}
\usepackage{array}
\usepackage{color}
\usepackage{colortbl}
\usepackage{cleveref}
\usepackage{bigints}
\usepackage{soul}
\usepackage[normalem]{ulem}

\journal{Journal of Power Sources}
\usepackage{etoolbox}

\begin{document}

\begin{frontmatter}

\title{Tuning Nucleation Site Distribution to Regulate Lithium Dendrite Growth}

\author{Paula V. Saravia$^{1,2,\dagger}$}

\author{Muriel Zampieri$^{3,4,\dagger}$}

\author{Ezequiel P. M. Leiva$^{1,2}$}

\author{Guillermina L. Luque$^{1,2}$}

\author{Andrea Calder\'on$^{1,4}$}

\author{Fabián Vaca Ch\'avez$^{3,4}$}

\author{S. Alexis Paz$^{1,2,*}$}
\ead{apaz@unc.edu.ar}

\address{1) Universidad Nacional de C\'ordoba. Facultad de Ciencias Qu\'imicas. Departamento de Qu\'imica Te\'orica y Computacional, X5000HUA,  C\'ordoba, Argentina.}

\address{2) Consejo Nacional de Investigaciones Científicas y Técnicas (CONICET), Instituto de Investigaciones en Fisicoquímica de Córdoba (INFIQC), X5000HUA, Córdoba, Argentina.}

\address{3) Universidad Nacional de Córdoba. Facultad de Matemática, Astronomía, Física y Computación. Grupo de Resonancia Magnética Nuclear. Córdoba, Argentina. }

\address{4) Consejo Nacional de Investigaciones Científicas y Técnicas (CONICET), IFEG. Córdoba, Argentina.}

\address{$\dagger$ Contributed equally to this work} 
\address{$*$ Corresponding author}

\date{2026}

\begin{abstract}         
Lithium metal is a promising anode material for high-energy batteries, but dendrite formation limits its practical use. We combine Brownian dynamics simulations of potentiostatic Li deposition with graph-based analysis to investigate how nucleation-site distribution governs dendrite growth. We vary nucleation-site density across regular and disordered arrangements. Under mass-transport-limited conditions, these changes alone can shift growth from mossy-like to needle-like. Decomposing each deposit into trees rooted at the nucleation sites reveals a tree-like competition mechanism, analogous to trees competing for sunlight. As neighboring sites get closer, lateral growth is hindered and fewer sites develop independent trees. Dendrites that gain an early advantage intercept more incoming Li$^+$ flux, growing vertically while screening their neighbors. An isolated nucleation site grows extensively while remaining mossy-like. Needle-like dendrites develop deeper connectivity paths, linking their topology to this competition. Nucleation-site distribution also shapes local Li$^+$ concentration gradients. Breaking the spatial symmetry of the active surface selects the dominant dendrite and inclines its growth toward the non-reactive region, suggesting that surface patterning can steer dendrite growth. Calculated $^7$Li NMR spectra provide complementary signatures of both morphologies through spectral skewness and peak shift.
\end{abstract}         
\end{frontmatter}

\section{Introduction}

Lithium-ion batteries (LIBs) are widely used due to their high energy density and long cycle life; however, the growing demand for mobile energy storage requires improved performance in terms of energy density, lifetime, and safety \cite{Niu2024}. Traditional graphite anodes no longer meet these advanced requirements, which has led to growing interest in lithium metal as an anode due to its ultra-high specific capacity, low density, and lowest redox potential. Several critical challenges still prevent its practical application in lithium metal batteries (LMBs) \cite{Yang2024}. Irreversible reactions with electrolytes form solid electrolyte interphase (SEI) layers, and unstable SEI formation continuously consumes active lithium and electrolyte, leading to low Coulombic efficiency and rapid capacity decay. Dendrite growth during cycling produces dead lithium and may cause short circuits, increasing safety risks. Furthermore, repeated plating and stripping processes lead to volume changes, uneven lithium deposition. 

There are two main approaches to mitigating dendrite growth: promoting a homogeneous deposition that prevents dendrites from forming, or reshaping the dendrites to create a uniform deposit. Several strategies have been investigated to prevent dendrite formation from the beginning by modifying different components of the battery, including superficially and structurally modified separators \cite{Zhang2025, Gao2025, Tian2026}, electrolyte design and additives \cite{Zampieri2026, Wang2025, Li2025}, and surface engineering of the Li metal anode \cite{Peng2024,Lu2023}. The latter encompasses a broad range of approaches, from compositional modifications of the SEI \cite{Wang2026} to the application of protective coatings, such as those based on defective \cite{Shen2019} or functionalized boron nitride acting as Li$^+$ flux regulators \cite{Ma2021}, and the use of heterogeneous seeds that confine lithium deposition to predetermined locations \cite{Yan2016}. These surface engineering strategies modify multiple interfacial properties, including chemical reactivity and the thermodynamics and kinetics of interfacial processes. Among these effects is the spatial distribution of lithium nucleation sites, which determines where lithium is deposited and, consequently, how the resulting deposit evolves. In this regard, the size and density of lithium nuclei are known to depend strongly on the deposition conditions \cite{Pei2017}.

Alternatively, several approaches have been proposed that, rather than suppressing dendrite formation, aim to control the direction in which dendrites grow to obtain a compact deposit. Instead of allowing lithium to grow vertically toward the separator, where it may cause internal short circuits, some strategies promote lateral growth, parallel to the electrode surface. For instance, Zou et al. designed a copper current collector divided into micro-compartments and capped with an insulating polyimide layer, so that the electric field inside the compartments guides dendrites to grow parallel to the separator and keeps them confined within the electrode \cite{Zou2018}. Similarly, parallelly-aligned MXene layers guide lithium nucleation and growth along the surface of the nanosheets, giving rise to horizontal lithium deposition \cite{Zhang2019}, while 3D porous Cu@Li$_3$N core--shell protective layers force dendrites to grow laterally into an interconnected network \cite{Li2024}.

In order to study how to suppress or mitigate the growth of dendrites, it is essential to have the right tools with which to characterise them. Experimentally, morphological studies are conducted using optical microscopy \cite{Wood2016}, scanning electron microscopy (SEM) \cite{Nicolas2025}, cryogenic focused ion beam SEM (cryo-FIB/SEM), and cryogenic transmission electron microscopy (cryo-TEM) \cite{Fang2021}. Atomic force microscopy (AFM) and electrochemical atomic force microscopy (EC-AFM) track the evolution of surface topography during electrochemical reactions \cite{Shi2023}. Additionally, Kelvin probe force microscopy analyzes surface potential in relation to the electronic properties of electrodes \cite{ToARan2024}. FTIR and XPS are primarily used to analyze the chemical composition of the SEI layer and to probe the chemical and physical states of materials before, during, and after dendrite formation \cite{Rahman2026,Plebani2025}. Although these techniques do not image dendrites directly, they provide valuable information by revealing how surface chemistry influences the uniformity of Li deposition and dendrite nucleation. In addition, some of these techniques, such as XPS, can only be performed post-mortem, which means that the cell must be disassembled and its materials extracted for analysis, making them destructive techniques. In contrast, NMR provides a more direct approach to dendrite characterization by distinguishing bulk Li from porous dendritic Li via signal-intensity differences, thereby enabling quantitative monitoring of dendrite formation. NMR spectroscopy distinguishes ionic Li$^+$ in electrolytes/SEI (narrow signal) from metallic Li$^0$ in dendrites (broad, Knight-shifted peak), enabling detection and quantification of total metallic lithium including "dead" lithium. The lineshape of the metallic peak directly reports on dendrite morphology, while changes in peak position, intensity, and shape correlate with operating conditions. This allows real-time, non-invasive tracking of dendrite evolution \cite{Zhou_nmr_2025, Wang_nmr_2025, Tao2023, Liang2023, Chang2015}.

Computational approaches complement experimental characterization by providing microscopic insight into the mechanisms governing lithium nucleation and growth \cite{Xu2022}. Coarse-grained models enable the investigation of collective processes at the lithium metal interface during electrodeposition \cite{Kong2020,mayers_2012}, while density functional theory (DFT) provides insight into the energetics of lithium interactions with the substrate \cite{Brizuela2025}. Molecular dynamics (MD) simulations, in turn, provide access to the temporal and spatial evolution of lithium deposits, allowing the interplay between nucleation, atomic rearrangement, and morphological development to be investigated \cite{saravia2025,Lai2023}. Beyond characterizing the resulting morphologies, these simulations allow the interplay between ionic transport and deposit growth to be investigated, providing insight into how local deposition processes give rise to the collective behavior of growing dendrites. Moreover, computational models allow the initial electrode geometry and the spatial arrangement of nucleation sites to be systematically prescribed, making it possible to explore their influence on subsequent growth dynamics. The detailed structural information provided by these simulations also enables the characterization of deposits in terms of both geometrical and topological descriptors, as well as the calculation of experimentally accessible observables such as NMR spectra \cite{Maldonado2024}.

In the present work, we employ Brownian dynamics simulations to investigate how the spatial distribution of lithium nucleation sites on the anode surface influences dendrite growth under mass-transport-limited deposition conditions. We focus on the geometric aspects of surface engineering by systematically varying the density and degree of spatial order of the nucleation sites, without explicitly accounting for interfacial energetics or surface chemistry. By combining the analysis of growth dynamics with geometrical and graph-based structural descriptors, we investigate the mechanisms linking the initial nucleation patterns to the morphology and topology of the resulting deposits. We also explore whether preferential growth directions can be induced by modifying the spatial distribution of active sites on the electrode surface. Finally, we calculate the corresponding $^7$Li NMR spectra to investigate how differences in deposit morphology manifest in experimentally accessible spectral features. Overall, this work aims to provide a mechanistic understanding of the role of nucleation site organization in lithium dendrite growth and its implications for surface engineering strategies.

\section{Simulation Methods}

\textbf{Molecular Dynamics.}
Molecular Dynamics calculations were performed to simulate potentiostatic lithium metal deposition onto planar electrodes. The model was previously described by Saravia \etal \cite{saravia2025}, and its implementation is open source and publicly available on GitHub \cite{saravia2023}. In this model, lithium ions are described using Brownian dynamics of hard-spheres ($r_{HS}=1.6$~\AA). Deposition events may occur with a probability $\rho$ when a Li$^+$ particle reaches a Li metal atom within the corresponding interaction distance $r=2r_{HS}=3.2$~\AA. Although different values of $\rho$ lead to different cell overpotentials, in the present work we chose $\rho=1$ for all simulations, which corresponds to a current density fully controlled by mass transport~\cite{mayers_2012,saravia2025}. Further details on the influence of $\rho$ on the resulting current density profiles are described in our previous work~\cite{saravia2025}. 

The simulation box is a rectangular prism, where the $xy$-plane at $z = 0$ represents the electrode surface. The region extending from this surface up to $z = 280$ \AA\ represents the Solid Electrolyte Interphase (SEI). On top of that, from $z=280$ to 300~\AA , a particle reservoir is implemented via Grand Canonical Monte Carlo to ensure a constant chemical potential. The initial number of Li$^+$ corresponds to a concentration of 1~M, as is frequently used in coin cells with LiPF$_6$ in carbonate-based solvents or other common electrolytes \cite{hubble2022,xu2014}. Simulations run for 7.5 $\times$ 10$^6$ steps, corresponding to 7.5~ms. Four independent simulations were carried out for each initial configuration, as indicated in Table S1, and the results are presented as averages.

Three surface order degrees were considered in this work: crystalline, partially disordered, and fully disordered (see Fig. 1a). Crystalline surfaces are modeled as regular hexagonal or square lattices, constructed geometrically using the Atomic Simulation Environment package~ \cite{hjorthlarsen2017}. These correspond to hcp(0001) and bcc(100) lithium surfaces, respectively. Disordered conformations were generated by performing 2D Brownian dynamics on the nucleation sites within the $xy$-plane, starting from an initial crystalline structure. To quantify the resulting positional randomness, we computed the standard deviation of the distances between the closest neighbor pairs ($\sigma_d$):
\begin{equation}
\sigma_d = \sqrt{\frac{1}{N} \sum_{i=1}^N (d_i - \bar{d})^2}\quad; \quad  d_i = \min_{j \neq i} \lVert \mathbf{r}_i - \mathbf{r}_j \rVert 
\label{eq_sigma}
\end{equation}
where $\mathbf{r}_{i,j}$  is the position of the nucleation site $i,j$ in the $xy$-plane and $\bar{d}$ is the average of all $d_i$. Note that for crystalline lattices, $\sigma_d=0$. In contrast, for a fully disordered configuration, $\sigma_d$ approaches a global maximum, denoted $\sigma_{max}$. This value can be computed by averaging sufficiently long 2D Brownian trajectories or by using uniform random distributions. Between these extremes, we define a partially disordered distribution as the set of surface conformations that correspond to $\sigma_{max}/2$. These were extracted directly from the 2D Brownian simulations after calculating $\sigma_d$ versus simulation time.

Upon deposition, Li particles become immobilized in contact with an existing metallic particle, at a center-to-center distance of \(2r_{\mathrm{HS}}\). A graph representation of the deposit can then be constructed by representing each particle as a node and each contact as an edge. To characterize the dendritic structures, we reconstructed their connectivity using the \textit{Graph} class of the NetworkX Python package~\cite{SciPyProceedings_11}, taking periodic boundary conditions into account. In this representation, each initial Li nucleation site is designated as the root of a dendritic tree.

When a deposited particle comes into contact with two or more metallic particles, the resulting graph may contain cycles or connect structures originating from different nucleation sites. Cycles were removed by constructing a minimum spanning tree for each connected component, using interparticle distances as edge weights. For components containing two nucleation sites, the node with the highest $z$ coordinate along the unique path between their roots was removed, thereby separating the component into individual trees. Each tree was thus unambiguously associated with its initial nucleation site, which was designated as its root. This procedure allowed us to determine the total number of dendritic trees and to extract geometrical and topological descriptors for each individual tree.

ChatGPT (OpenAI) and Claude (Anthropic) were used to assist with the development and revision of some scripts for dendrite analysis and visualization. All code was reviewed and validated by the authors.

\textbf{NMR spectra.} The NMR spectra of the dendrites resulting from MD simulations were calculated using the procedure previously reported by Maldonado-Ochoa~\etal\ \cite{Maldonado2024}. Dendrite presence induces field inhomogeneities, resulting in NMR signal shifts. By representing the specific dendritic architecture as a spatial magnetic susceptibility distribution, $\chi(\mathbf{r})$, a Fourier-based method is used to compute the resulting magnetic field perturbations. The local field at the nuclei determines the frequency distribution of the calculated NMR free induction decay (FID) signal, establishing a direct link between the geometry of the dendrites and the shape of the spectrum. The implementation of this method is available on GitHub \cite{GitHub_Maldonado2024}. 

Dendritic structures resulting from MD simulations were mapped onto a 3D mesh with a resolution of 0.8~\AA. The voxels in this mesh distinguish between occupied and free space, defining a binary three-dimensional representation of the dendritic microstructure suitable for subsequent NMR calculations. Consistent with the MD simulation, the dendrite’s 3D morphology is constructed by assigning each lithium atom a spherical volume of radius $r_{HS}$, effectively discretizing the structure. In our simulation, we assume ultra-high-field conditions ($B_0$ field of 28.2 T) to maximize the dendrite-to-bulk signal ratio as much as possible.

\section{Results and discussion}

The initial configuration of the electrode is constructed by placing a number of lithium nucleation sites at predetermined positions on the surface, according to different in-plane spatial arrangements. We then examine the effect of varying these initial distributions on the subsequent dendrite growth. The situation is analogous to choosing where to plant seeds in a field, knowing that their spatial arrangement will directly influence the growth of the resulting forest. 

Let us follow this analogy a bit further. In a sowing process, the two main variables are the number of seeds and their spatial arrangement, the latter being determined by the sowing method. For example, in broadcast seeding, seeds are randomly scattered over the field and some of them may end up close to one another. In contrast, direct drilling places seeds at controlled positions, producing a more regular and predefined spatial pattern. Inspired by this analogy, we characterize the distribution of lithium nucleation sites using two key descriptors: the density of nucleation sites and the surface order degree. The former, denoted by $\eta$, quantifies the number of nucleation sites per unit area and is expressed here as the percentage of the simulation cell area occupied by the projected nucleation sites. The latter characterizes the uniformity of the spatial arrangement through the standard deviation of the nearest-neighbor distances, as defined in the Simulation Methods section. While regular lattices exhibit identical nearest-neighbor distances, introducing positional disorder leads to a broader distribution of these distances, allowing some nucleation sites to be closer to one another than others. These two descriptors allow us to explore the effects of both the abundance of nucleation sites and their spatial organization on subsequent dendrite growth. The analogy between dendrite growth and tree growth is recurrent throughout this work, as it provides an intuitive framework for interpreting the observed morphologies and growth dynamics.

\begin{figure}[h!]
\begin{tikzpicture}[box/.style={fill=white,draw,rectangle,rounded corners=1ex,minimum width=3ex,minimum height=3ex}]
\path node(fA){\includegraphics[width=16cm]{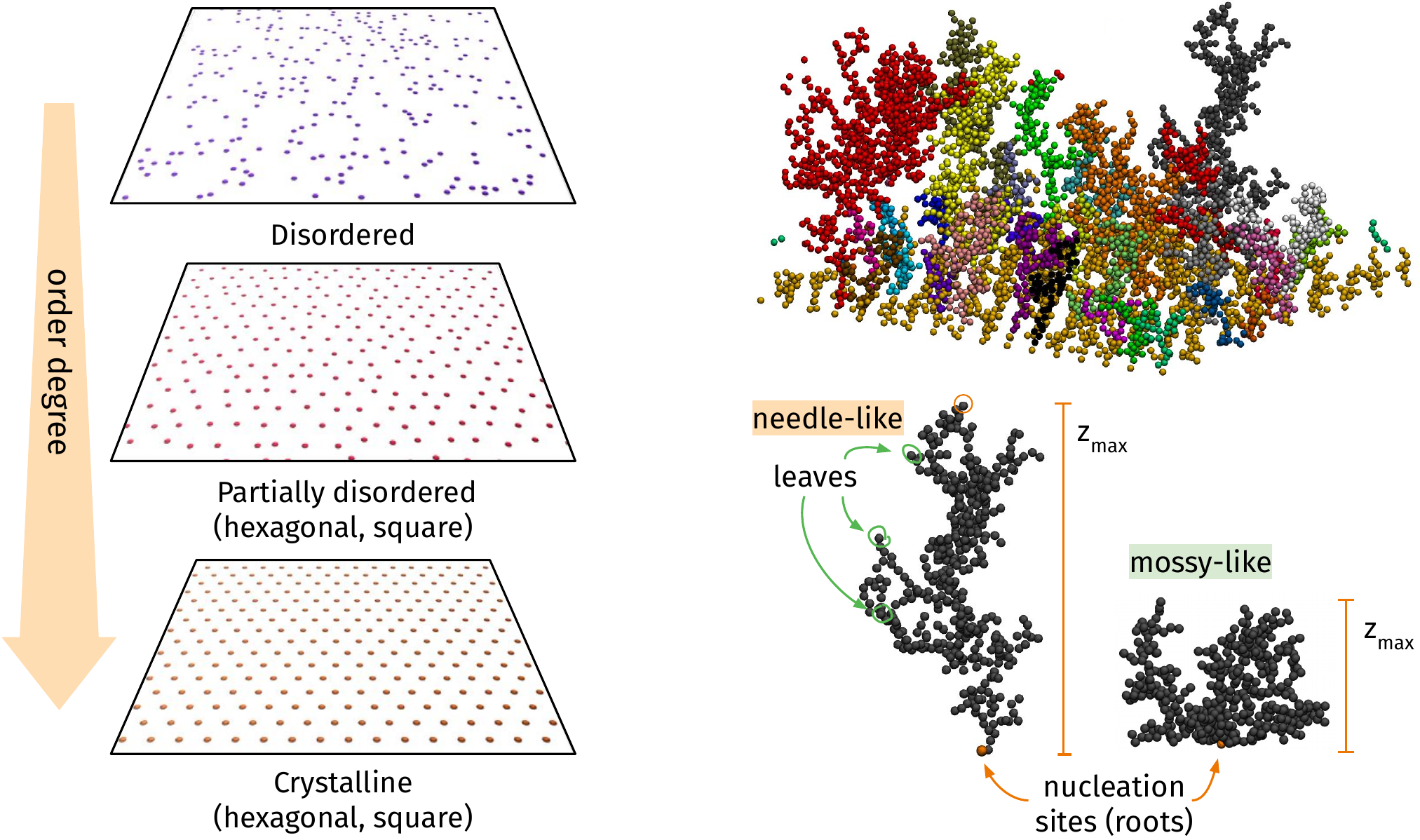}};
\path(fA.north west) ++(0,0) node(a)[box]{a};
\path(fA.center) ++(0,5) node(b)[box]{b};
\path(b|-fA)    ++(-0.1,0) node(c)[box]{c};
\end{tikzpicture}
\caption{(a) Schematic representation of initial nucleation site distributions for the hexagonal lattice at $\eta=5~\%$ and different surface order degrees (see eq.~\ref{eq_sigma}). (b) Final dendritic structure resulting from deposition on a hexagonal initial Li surface with $\eta=5~\%$. Different colors correspond to different ``trees''. (c) Representative examples of mossy-like and needle-like individual trees, highlighting the nucleation site (orange), some final leaves, and maximum height ($z_{max}$). Despite containing the same number of atoms, their morphologies differ dramatically due to the different initial electrode surfaces, as explained in the text.}
\label{f_dendritas}
\end{figure}

To explore influence of surface order degrees on dendrite growth, we considered three types of nucleation-site distributions: crystalline, partially disordered, and fully disordered. The crystalline configurations correspond to ideal hexagonal or square lattices, whereas the partially disordered configurations are generated by introducing positional disorder into these lattices. Fig. \ref{f_dendritas}a illustrates the three order degrees using a hexagonal lattice (hcp(0001)) as an example. Further details on the construction of these structures are provided in the Simulation Methods Section.

We define the density of nucleation sites, expressed as a percentage,
as follows:
\begin{equation}
\eta= \frac{n\pi(r_{HS})^2}{A_{\mathrm{cell}}} \cdot 100
\label{eq_nucleation}
\end{equation}
where $n$ is the number of nucleation sites, $r_{HS}$ is their hard-sphere radius, and $A_{\mathrm{cell}}$ is the simulation cell area. The maximum density is reached when the lattice parameter equals $2r_{HS}$, corresponding to 81~\% for the square lattice and 93~\% for the hexagonal lattice. For both partially disordered and disordered surfaces, the maximum density reached was 50~\%. All the exact values are reported in Table S1 of the Supporting Information.

Once the initial configuration of the electrode surface is built, we start the simulation of lithium deposition. Fig. \ref{f_dendritas}b shows a representative final electrode configuration after 7.5~ms of MD simulation. We focus on analyzing these structures by decomposing them into multiple ``trees'' emerging from the nucleation sites. Given the nature of our deposition model, every deposited metal bead has at least one neighbor at a distance of 2$r_{HS}$, and therefore the entire deposit can always be mapped onto a set of tree graphs whose roots are the nucleation sites. Furthermore, when connectivity is defined using a cutoff distance of 2$r_{HS}$, and because the simultaneous deposition of a lithium ion onto two metal atoms is exceedingly rare, $99.9$\% of the trees can be unambiguously associated with a single root.

This definition allows us to compute several graph-based structural metrics for each individual tree, such as the number of atoms, the height, the radius, and others. More importantly, by decomposing the deposit into its constituent trees, the morphology of the entire electrode can be characterized statistically from the distributions of these local descriptors. In this way, global properties of the deposit emerge from the population of dendritic trees that compose it. For example, different trees are distinguished by different colors in Fig.~\ref{f_dendritas}b, whereas Fig.~\ref{f_dendritas}c compares two individual trees extracted from different simulations. Note that, although the selected structures contain the same number of atoms, their morphologies are markedly different, with the tallest dendrite being approximately twice the height of the other. These two cases resemble the usual classification of lithium deposits into needle-like and mossy-like dendrites, widely described in experimental literature~\cite{Hao2025, Frenck2019, Jana2017}.

\subsection{Morphological characterization of dendrite trees}

\begin{figure}
\centering
\includegraphics[width=13cm]{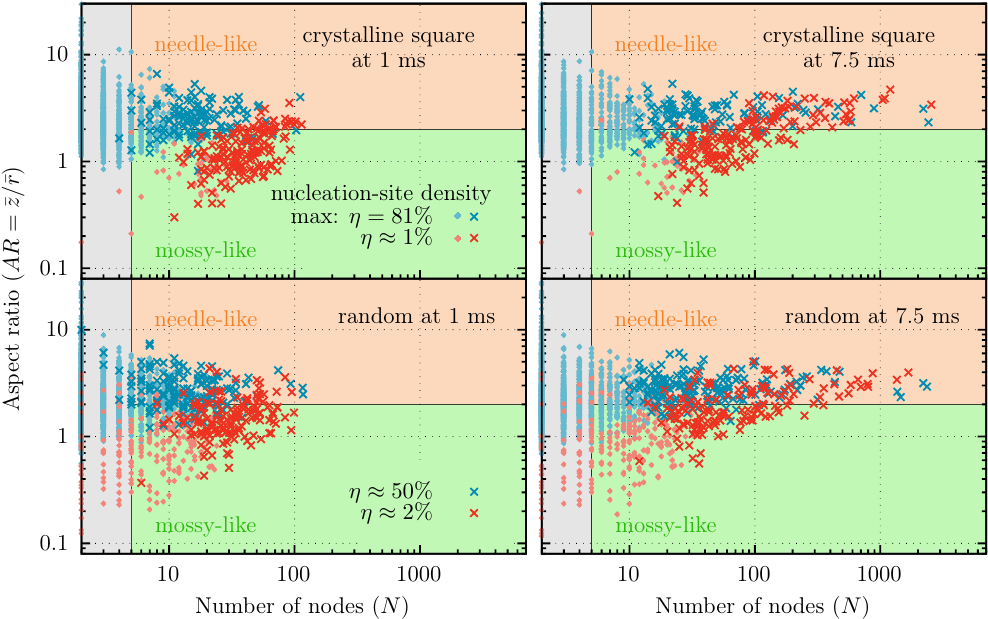}
\caption{Scatter plots of dendrite aspect ratios as a function of the number of nodes, $N$, for two nucleation-site distributions, a regular square lattice and a random distribution, after $t=1$ and $7.5$ ms of deposition. Each point represents an individual dendritic tree containing $N$ nodes. Colors distinguish the lowest and highest initial nucleation-site densities. Crosses indicate dendrites that incorporated more than five additional Li atoms between 1 and 7.5 ms, whereas lighter dots represent those that incorporated five or fewer. The horizontal line at $AR = 2$ separates needle-like from mossy-like morphologies. Only trees with $N>5$ were included in the morphological classification.}
\label{f_morf}
\end{figure}

To quantitatively distinguish between these two morphologies, we found the average vertical
position of the nodes, $\bar{z}$, and their average radial distance from the initial nucleation site (the root), $\bar{r}$,
particularly useful, where the radial distance refers to the projection onto the $xy$-plane.
Their ratio,
\begin{equation}
\displaystyle AR=\frac{\bar{z}}{\bar{r}},
\end{equation}
defines an effective aspect ratio for the dendrite. Large values of $AR$ correspond to elongated
structures, whereas lower values are characteristic of more compact morphologies. In the
following, we adopt an aspect ratio threshold of $AR=2$ to distinguish between these two
morphologies, classifying dendrites with $AR>2$ as ``needle-like'' and those with $AR<2$ as
``mossy-like''. We further restrict this classification to dendrites containing more than
five nodes to avoid classifying very small trees, for which $\bar{r}$ can be artificially
small and strongly affected by the discrete nature of the structure, leading to anomalously
large values of $AR$.

The joint distributions of the number of nodes, $N$, and aspect ratio, $AR$, of the dendritic trees observed at an early stage (1 ms) and final simulation time (7.5 ms) are shown in Fig.~\ref{f_morf}, together with the $AR=2$ criterion to classify their morphology. The figure focuses only on the lowest (red) and highest (blue) nucleation-site densities for two representative nucleation site distributions: a regular square lattice and a random distribution. The low-density cases are approximately 1~\% for the square lattice and 2~\% for the fully disordered surface. For the highest density values, we selected $\eta=81\%$ for the square surface and $\eta=50\%$ for the disordered surface. The hexagonal lattice systems were found to exhibit behavior very similar to that of the square lattices, whereas all the partially disordered case distributions show intermediate behavior between the corresponding regular and random cases (see Figs.~S7 and S8 in the Supporting Information).

Fig.~\ref{f_morf} shows that the nucleation-site density has a pronounced effect on dendrite morphology from the early stages of deposition. Dendrites grown at higher nucleation-site density (blue symbols) tend to exhibit larger values of $AR$ than those grown at lower density. Using the $AR>2$ criterion, after the first 1 ms of deposition, the fraction of needle-like dendrites at low density is $0.12$ for the regular square lattice and $0.13$ for the random distribution. In contrast, at the highest density, these fractions increase to $0.64$ and $0.67$, respectively.

This behavior can be understood in terms of competition among growing dendrites. As nucleation-site density increases, the available space between neighboring dendrites is progressively reduced, and lateral growth becomes increasingly hindered. Dendrites that gain an early growth advantage can then extend above their neighbors and progressively intercept a larger fraction of the incoming particles, further suppressing the growth of the surrounding dendrites. Competition, therefore, becomes increasingly hierarchical: a subset of dendrites continues to grow preferentially, predominantly in the vertical direction, while neighboring dendrites become progressively screened. This resembles our earlier analogy between dendritic growth and the competition among real trees for sunlight.

As deposition proceeds, the fraction of needle dendrites increases in all cases. For the systems shown in  Fig.~\ref{f_morf}, it reaches $0.30$ and $0.24$ for the regular square and random distributions, respectively, at the lowest density of nucleation sites, and $0.70$ and $0.71$ at the highest one. This behavior is expected within the proposed competition mechanism: dendrites that are initially mossy-like continue to grow and eventually interact with neighboring trees, progressively promoting preferential growth in the vertical direction. Consistently, our simulations show that, at sufficiently long deposition times, the amount of deposited lithium tends to converge toward similar values for the different systems, as shown in Fig. S2 of the Supporting Information. Taken together, these observations suggest that the influence of the initial nucleation sites distribution and their density progressively decreases as deposition proceeds, with the deposits tending toward increasingly similar and predominantly needle-like morphologies.

Interestingly, the random distribution also reveals a distinctive signature of the competition mechanism. A random arrangement of nucleation sites produces a broader distribution of nearest-neighbor distances than a regular lattice and, consequently, allows some nucleation sites to be much closer to one another. These locally short distances can trigger competition already at the early stages of deposition. To highlight this effect, in Fig.~\ref{f_morf} we distinguish dendrites that grow by more than five nodes between 1 and 7.5 ms from those that exhibit little or no growth over the same period. The latter, represented by lighter dots, are considerably more abundant for the random distribution than for the regular lattice. These poorly growing dendrites can be interpreted as the ``losers'' of the competition process: their growth is suppressed by neighboring dendrites that acquire an early advantage. This difference is particularly pronounced at low nucleation-site density, where very short nearest-neighbor distances are absent by construction in a regular lattice but can still occur locally in a random distribution.

At the opposite limit, the one of high nucleation-site density, the distinction between nucleation site distributions progressively disappears. Here, we compare the $\eta =81\%$ for the square surface, and $\eta=50\%$ for the fully disordered surface. As the density of nucleation sites increases, the substrate approaches the behavior of an effectively active two-dimensional surface, with potential growth sites distributed throughout the plane. Competition can therefore set in from the earliest stages of deposition regardless of the original spatial arrangement of the nucleation sites. This explains why the differences between regular and random distributions become comparatively small at high nucleation-site density.

An additional signature of competition at the early stages of deposition is provided by the fraction of initial nucleation sites that fail to develop into dendritic trees. To quantify this effect, we have defined the tree growth expectation (TGE) as the ratio between the number of dendritic trees and the initial number of Li nuclei: 
\begin{equation}
    \text{TGE} = \frac{\text{Number of trees}}{\text{Number of initial Li nuclei}}.
    \label{eq_tge}
\end{equation}
Thus, a TGE close to unity indicates that most nucleation sites develop into individual dendritic trees, whereas lower values indicate that a fraction of the initial nuclei is suppressed during growth.

\begin{figure}[h!]
\centering
\includegraphics[width=8cm]{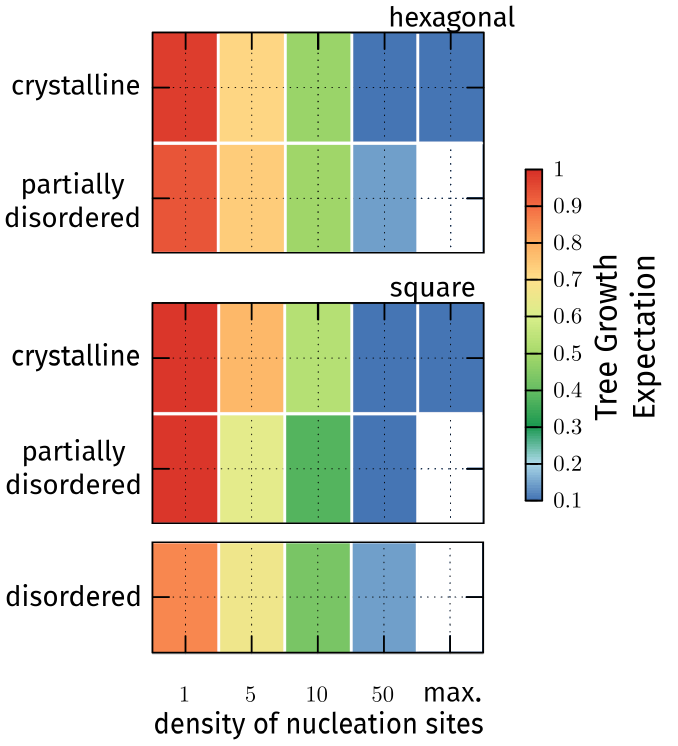}
\caption{
   Heat map of the Tree Growth Expectation (TGE) of the final dendritic structures. White regions indicate conditions for which no data are available. From top to bottom: hexagonal surfaces (regular and partially disordered), square surfaces (regular and partially disordered), and fully disordered surfaces. The maximum nucleation-site densities (max.) are $\eta = 93\%$ and $81\%$ for regular hexagonal and square lattices, respectively.}
    \label{f_tge}
\end{figure}

The TGE results are shown in Fig.~\ref{f_tge} as a heat map of the values corresponding to each initial configuration against the density of nucleation sites. The maximum densities are $\eta=93\%$ for the regular hexagonal lattice and $\eta=81\%$ for the regular square lattice. The white regions correspond to crowded random configurations that could not be generated satisfying the minimum allowed distance of 3.2~$\text{\r{A}}$ between nuclei. As the nucleation-site density increases, neighboring nuclei are more likely to compete from the earliest stages of deposition, preventing some of them from developing into independent dendritic trees. Regular lattices generally exhibit higher TGE values than disordered surfaces at comparable nucleation-site densities, consistent with their more uniform nearest-neighbor distances. In a disordered distribution, local fluctuations can place some nuclei unusually close to one another, favoring early competition and suppressing the growth of one of the competing nuclei.

The effect of partial disorder depends on the underlying lattice and the nucleation-site density. For the square lattice, the partially disordered surfaces have lower TGE than the crystalline surfaces in the nominal 5\% and 10\% density groups (Table~S3 of the Supporting Information). This is consistent with positional disorder bringing some neighboring nuclei closer together, intensifying local competition and reducing the fraction of nucleation sites that develop into independent dendritic trees. The corresponding hexagonal cases have similar TGE values at these densities.

Together with the morphological analysis above, these results provide a consistent picture of dendrite growth controlled by competition between neighboring trees. When nucleation sites are widely separated, dendrites can initially expand laterally with little interference from their neighbors, favoring more compact, mossy-like morphologies. As the distance between neighboring sites decreases, their growth regions begin to overlap and competition for incoming Li ions becomes increasingly important. Some dendrites then gain an early advantage and continue to grow, increasingly in the vertical direction, while others are progressively screened or may fail to develop altogether. The same competition mechanism therefore accounts for both the increase in needle-like morphologies and the decrease in TGE with increasing density of nucleation sites.

Further support for this interpretation is provided by the separate distributions of the vertical and lateral dimensions of the dendrites (see Fig. S1). While the maximum vertical extension, $z_{\max}$, shows comparatively small differences among different nucleation-site densities, the lateral extension, $r_{\max}$, is markedly larger at low density, consistent with the more mossy-like morphologies identified from the aspect-ratio analysis. These results provide complementary evidence that increasing competition at higher nucleation-site densities restricts lateral growth and favors the emergence of more vertically elongated, needle-like morphologies.

\subsection{Topological characterization of dendrite trees} 

\begin{figure}[htbp]
\begin{tikzpicture}[box/.style={fill=white,draw,rectangle,rounded corners=1ex,minimum width=3ex,minimum height=3ex}]
\path node(fA){\includegraphics[width=17cm]{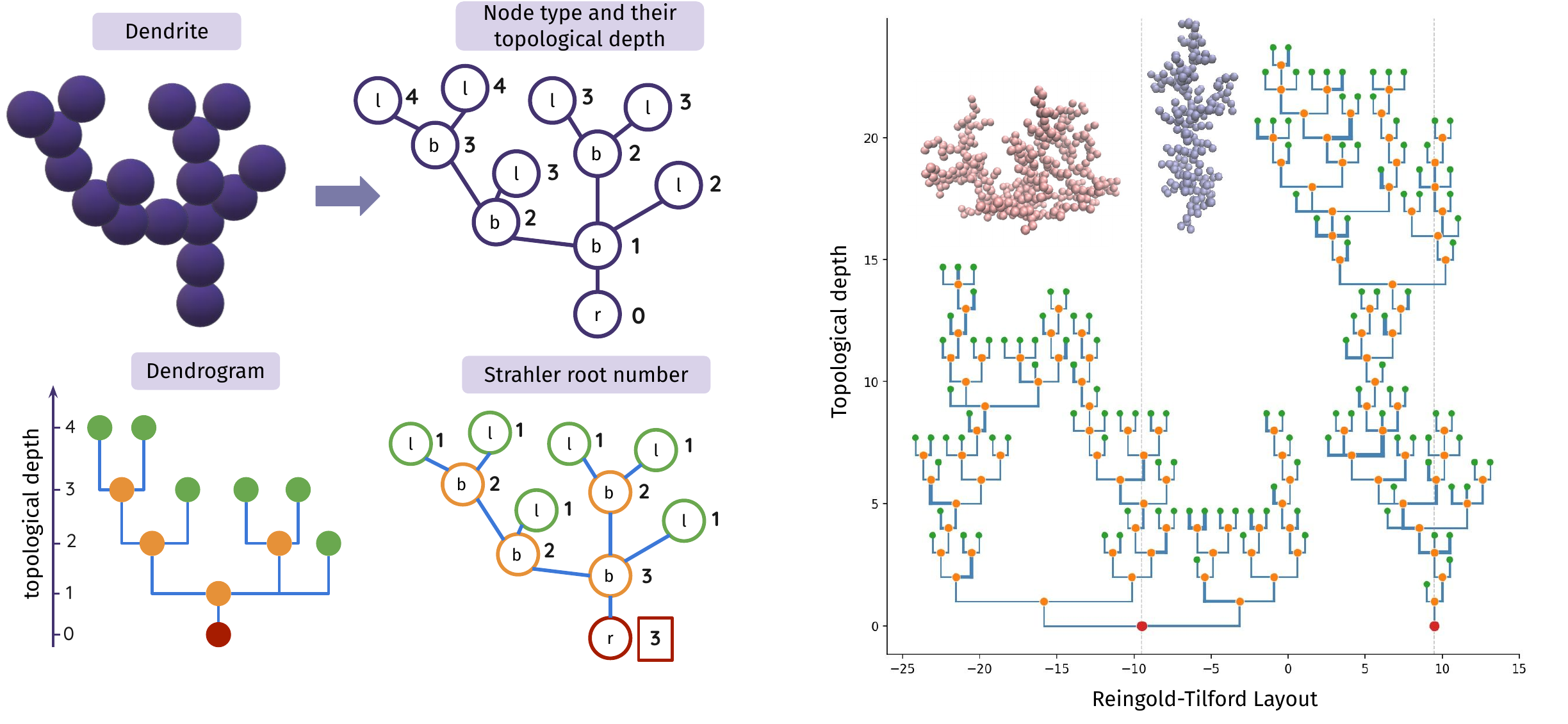}};
\path(fA.north west) ++(0,0) node(a)[box]{a};
\path(fA.center) ++(0,4) node(b)[box]{b};
\end{tikzpicture}
\caption{ (a) Schematic representation of an individual dendritic tree and its associated topological graph, indicating the node types (root, leaf, or branching node), their topological depths, the corresponding dendrogram,
and Strahler orders. (b) Dendrograms for the mossy-like and needle-like trees, showing their topological depths in a Reingold-Tilford layout. Line thickness is proportional to the branch length (number of atoms in a specific branch).}
\label{f_dend}
\end{figure}

The decomposition of the lithium deposit into individual trees provides not only a convenient statistical description but also direct access to its topological organization. A graph-based representation allows us to identify and analyze the different kind of nodes and their connectivity. The root node, leaf nodes (i.e., those with only one neighbor) and branching nodes (i.e. strictly more than two neighbors), together with their connectivity, can be used to represent each tree as a dendrogram, providing a simple and intuitive visualization of the structural complexity of the deposit (see Fig. \ref{f_dend}a). Using a Reingold-Tilford layout~\cite{ReingoldTilford}, topological dendrograms are shown in Fig.~\ref{f_dend}b for typical mossy-like and  needle-like
dendrites.

For each dendritic tree, we computed the Strahler
number~\cite{Strahler} assigned to the root (hereafter referred as the Strahler root order) by using the Depth First Search algorithm~\cite{Tarjan1972}. This hierarchical metric quantifies the branching complexity of a tree-like network. Leaves are assigned a Strahler order of 1 and, by recursively following their connections towards the root, the Strahler order increases only when two branches of the same order merge. Therefore, the Strahler root order provides a topological measure of the hierarchical branching complexity of the tree \cite{Strahler, Esparza2014}. In addition, we calculated the maximum topological depth of each dendritic tree, defined as the maximum number of topological levels between any node and the root. The topological level counts the number of branch segments traversed from the root. The root is assigned level zero, and along any path away from the root, the level increases by one each time the path reaches a branching node or a leaf. While the Strahler root order characterizes branching complexity, the maximum topological depth provides a complementary measure of the tree's topological extension. Unlike the geometrical height of a dendrite, this quantity accounts for the number of successive branching levels, allowing us to distinguish structures with similar spatial dimensions but different internal connectivity patterns.

For instance, the mossy-like dendrite shown in Fig.~\ref{f_dend}b has a Strahler root order of 5, whereas the needle-like dendrite has a value of 4. Their dendrograms illustrate the different topological organizations captured by this metric: the mossy-like dendrite develops three major branches, whereas the needle-like dendrite has a single dominant branch. To assess whether the differences illustrated by these examples extend to the population, we classified dendrites by morphology and compared their distributions of topological descriptors.

\begin{figure}
    \centering
    \includegraphics[width=12cm]{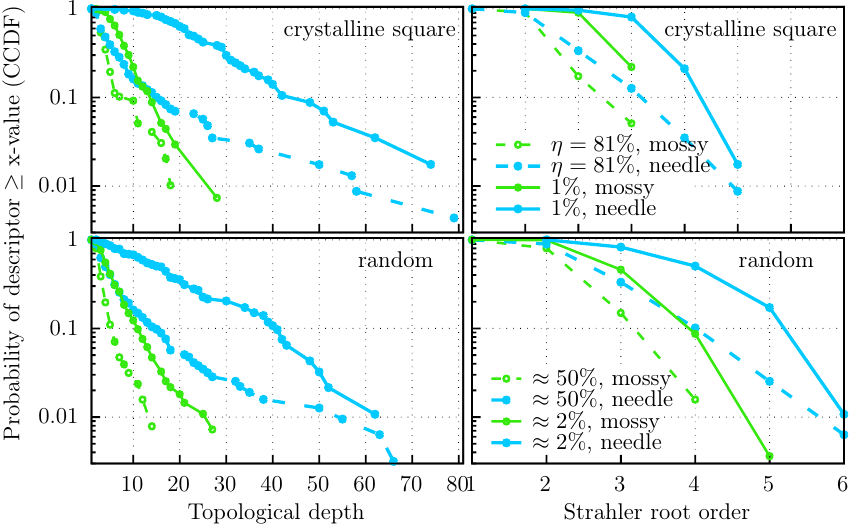}
    \caption{Complementary cumulative distribution functions (CCDFs) of the topological descriptors for two representative nucleation-site distributions, a regular square lattice and a random distribution, after 7.5 ms of deposition. Dashed lines correspond to the initial configurations with high nucleation-site density, and solid lines to the low density ones. Colors distinguish the needle-like and mossy-like populations, classified using the criteria $AR=2$ and $N>5$.}
    \label{fig:topobymorph}
\end{figure}

At the final deposition time, the topological distributions of the needle-like and mossy-like populations show clear differences (Fig.~\ref{fig:topobymorph}). Needle-like dendrites systematically extend toward larger maximum topological depths than mossy-like dendrites, as evidenced by their longer upper tails in the corresponding complementary cumulative distribution functions (CCDFs). The CCDF, defined as $\mathrm{CCDF}(x)=P(X\geq x)$,
represents the fraction of trees for which a given
topological descriptor $X$ (e.g. topological depth or Strahler root order) is equal to or greater
than a given $x$ value. This separation is particularly pronounced at low nucleation-site density. For example, at low density, the median maximum topological depth increases from 7 for mossy-like dendrites to 22 for needle-like dendrites on the square lattice, and from 4 to 15 on the random substrate. At high density, the separation around the median is weaker, but remains evident in the upper tail of the distributions.

The Strahler root order shows a similar, although considerably weaker, shift toward larger values for needle-like dendrites. Thus, the morphological selection toward vertically elongated structures is accompanied primarily by the development of deeper connectivity paths from the root, rather than by an equally pronounced increase in hierarchical branching complexity. Although this association is not evident from the global distributions and does not imply a one-to-one correspondence between morphology and topology, the distributions conditioned on morphological class reveal that needle-like dendrites have a greater propensity to develop topologically deeper structures and, to a lesser extent, higher branching complexity.

This distinction highlights the complementary nature of the geometrical and topological descriptions. The aspect ratio characterizes how a dendrite occupies physical space, whereas the graph-based metrics describe its topological complexity. Unlike the aspect ratio, which may change substantially as the spatial organization of a dendrite evolves, its graph topology develops cumulatively as new nodes and branches are incorporated. Topological descriptors may therefore retain information about the growth history that is no longer apparent from the final morphology alone. For instance, dendrites classified as mossy-like at early deposition times can subsequently become needle-like while progressively developing their topological structure. A morphological evolution from initially mossy deposits toward more elongated dendritic structures has also been observed experimentally~\cite{Bai2016}. Our simulations suggest that competition among neighboring deposits may contribute to such morphological transitions under mass-transport-limited conditions. Consequently, dendrites sharing the same final needle-like classification may have followed different growth trajectories and need not exhibit the same topological organization. This suggests that their final topology may retain a signature of the particular growth history leading to that morphology.

From this perspective, graph-based analysis adds a complementary level of information by providing an accumulated structural description of individual dendrites. In particular, topological depth appears especially informative, as it is strongly reduced in dendrites whose growth is competitively suppressed. More broadly, these results suggest that modulating dendrite competition through surface engineering may provide a route not only to modify deposit morphology, but also to tune its underlying topological organization. Since connectivity and branching architecture may ultimately influence macroscopic properties of the deposit, including electrical connectivity, ionic accessibility, mechanical stability, and deposition/stripping reversibility, establishing direct relationships between growth conditions, topology, and these properties represents an interesting direction for future work.

\subsection{Special cases: breaking symmetry and suppressing competition}

Two specific electrode configurations were also studied. Firstly, we consider the single nucleation site case. Despite the strongly reduced competition, the resulting dendrite grows substantially, reaching more than 5000 nodes in all replicas at the final simulation time, while remaining within the mossy-like regime. The average aspect ratio increases from approximately $AR=0.73$ at 1 ms to $AR=1.34$ at 7.5 ms, but remains below the $AR=2$ threshold adopted above for needle-like morphologies. Thus, substantial dendrite growth alone does not necessarily lead to a needle-like morphology. Instead, lateral growth remains important when competition is minimized, supporting the interpretation that competition between neighboring dendrites promotes vertical elongation.

At longer times, however, the lateral extension of the dendrite becomes sufficiently large for interactions with its periodic images to become relevant. The moderate increase in $AR$ observed during deposition may, therefore, partly reflect the gradual onset of this periodic competition. Nevertheless, even at the final simulation time, the dendrite remains below the needle-like threshold, reinforcing the contrast with the strongly competitive conditions discussed above.

\begin{figure}[h]
\centering
\begin{tikzpicture}
  \path node(A){\includegraphics[width=15cm]{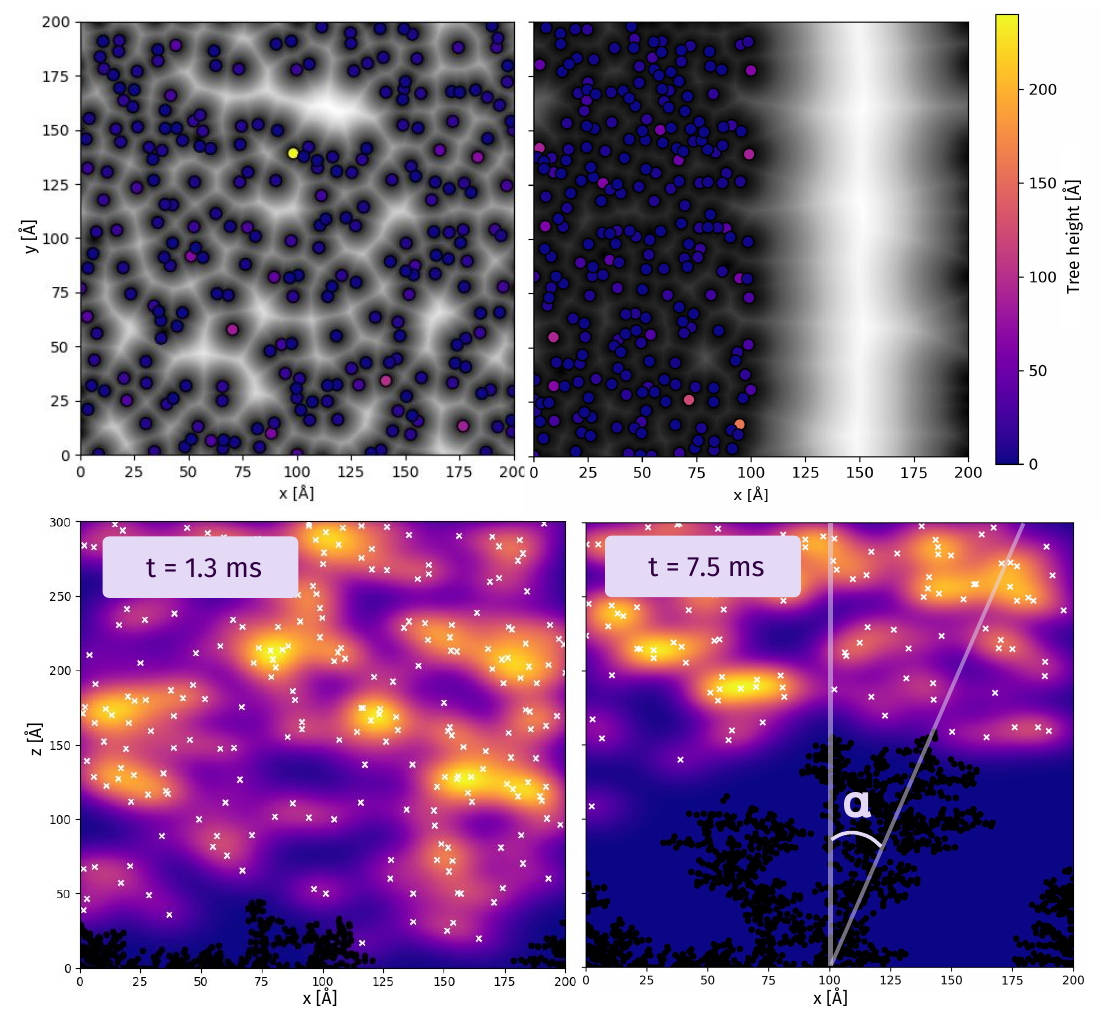}};
  \path(A.north east) ++(-15.5,-0.5) node(a)[fill=white,draw,rectangle,rounded corners=1ex,minimum width=3ex,minimum height=3ex]{a};
  \path(A.north east) ++(-15.5,-7.5) node(b)[fill=white,draw,rectangle,rounded corners=1ex,minimum width=3ex,minimum height=3ex]{b}; 
  \end{tikzpicture}
    \caption{
    a) Roots of each dendrite colored according to their maximum height, on top of a grayscale map that indicates the gaps in the initial configuration. Disordered electrode at 5\% density of nucleation sites (left), and half-occupied disordered electrode at 10\% density of nucleation sites (right). 
    b) Li dendrites (black dots), Li$^+$ (white crosses), and ionic concentration maps (represented by blurred yellow clouds) for different simulation times, indicating the polar angle $\alpha$ of the largest dendrite center of mass vector.}
    
    \label{fig:roots_ci}
\end{figure}  

Excessive dendrite growth cannot be attributed solely to the previously noted competition between nucleation sites. Fig.~\ref{fig:roots_ci}a (left panel) shows the roots of each dendrite, colored according to their maximum height, superimposed on a grayscale distance map which represents the distance to the nearest nucleation site. That is, lighter gray regions correspond to areas farther from any initial Li nucleus and therefore to larger gaps in the surface. Notably, the tallest dendrite in this configuration is rooted at the edge of the largest gap. Similar associations between tall dendrites and medium- or large-sized gaps were observed in several other disordered configurations. This spatial coincidence suggests that large gaps may locally favor dendrite growth by providing preferential access to the surrounding ionic flux. Such an advantage may become self-reinforcing: once a dendrite grows slightly above its neighbors, it can intercept a larger fraction of the incoming Li$^+$ and further suppress the growth of surrounding dendrites. However, the correspondence between gap size and dendrite growth is not deterministic, as expected from the stochastic nature of Brownian dynamics and the simultaneous competition among neighboring dendrites.

Importantly, however, the presence of a large gap does not necessarily imply directional growth per se. At low nucleation-site density on regular lattices, the available space is approximately isotropically distributed around each nucleation site, allowing dendrites to expand laterally and favoring mossy-like morphologies. This observation motivated us to consider an extreme case in which a large gap is deliberately introduced on only one side of the growing dendrites, thereby breaking this spatial symmetry. To this end, we simulated deposition onto a partially active surface, in which only half of the electrode ($0<x<100$~\AA) was active, with 10\%  nucleation-site density and a disordered initial distribution of Li nucleation sites. The resulting large non-reactive region creates a strongly anisotropic competitive environment for dendrites growing near the boundary of the active region.

Remarkably, breaking the spatial symmetry of the active surface produces a clear preferential growth: the tallest dendrite (located around $x =$ 100 \AA) emerges precisely at the boundary between the active and non-reactive regions (Fig.~\ref{fig:roots_ci}b). This observation directly supports the competition mechanism proposed above, since dendrites located at the boundary experience competition only from the active side while remaining exposed to ionic flux arriving from the non-reactive region.

Fig.~\ref{fig:roots_ci}b provides a direct visualization of the corresponding Li$^+$ concentration gradients. High ion-concentration regions are shown in yellow, individual Li$^+$ ions as white crosses, and deposited Li as black circles. The concentration maps reveal the progressive development of an asymmetric ionic environment around the boundary dendrite, which ultimately biases its growth toward the non-reactive surface.

The temporal evolution of individual dendrites provides further insight into the origin of this behavior. At $t=1.3$ ms, the dendrite rooted at approximately $x=75$~\AA\ in Fig.~\ref{fig:roots_ci}b is larger than that located at the boundary ($x\approx100$~\AA), indicating that the boundary dendrite does not initially have a growth advantage. As deposition proceeds, however, it progressively outgrows and eventually suppresses the neighboring interior dendrite.  The boundary dendrite can preferentially exploit the ionic flux arriving from the unoccupied region, biasing its growth toward the non-reactive surface.

This asymmetric ionic environment around the active surface boundary affects not only which dendrite grows, but also its growth direction, with the dominant dendrite progressively inclining toward the non-reactive region. To quantify this directional growth, we calculated the center-of-mass vector of the largest dendrite relative to its root position at the final simulation time ($t=7.5$ ms). The corresponding polar angle is $\alpha=(30\pm10)^\circ$, averaged over four replicas (Table~S4 in the Supporting Information). A three-dimensional representation of the center-of-mass vectors and angles is provided in Fig.~S3 of the Supporting Information.

More generally, these results highlight the importance of the initial spatial heterogeneity of the electrode surface in determining subsequent dendrite growth. The association observed between large gaps and some of the tallest dendrites suggests that the initial nucleation pattern may contain information about regions that are particularly susceptible to preferential dendritic growth. Surface gaps and defects should therefore not be regarded merely as passive geometrical features: by locally modifying competition and access to the ionic flux, they can provide an initial growth advantage that is subsequently amplified through the competitive mechanism. Even relatively small initial heterogeneities may thus evolve into pronounced differences in dendrite size and growth direction during deposition. This indicates that characterizing the initial spatial distribution of active sites and surface defects could provide a route to identifying regions with an enhanced propensity for dendritic growth before large dendritic structures develop.

These results suggest that engineering the spatial pattern of active and non-reactive regions may provide a means of steering dendrite growth rather than attempting to suppress it completely. A systematic exploration of such surface designs will require further investigation in future work. Controlling the preferred growth direction could help preserve the initial anode morphology and mitigate the development of large morphological inhomogeneities. In situations where complete suppression of dendrite formation is not feasible, promoting lateral growth through appropriately patterned surfaces may also facilitate more reversible deposition/dissolution processes, potentially improving electrochemical stability and cyclability~\cite{Zou2018, Zhang2019, Li2024}.

\subsection{NMR spectra} 

\begin{figure}[h]
\begin{tikzpicture}
  \path node(A){\includegraphics[width=15cm]{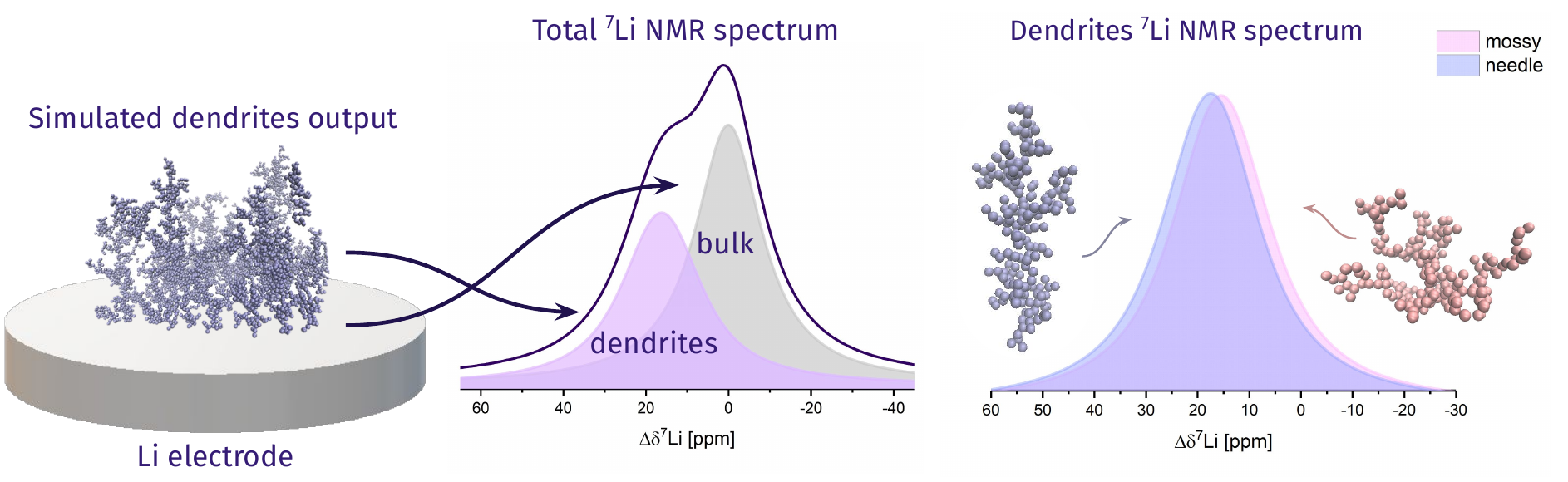}};
  \path(A.north east) ++(-15.9,-0.5) node(a)[fill=white,draw,rectangle,rounded corners=1ex,minimum width=3ex,minimum height=3ex]{a};
  \path(A.north east) ++(-5.9,-0.5) node(b)[fill=white,draw,rectangle,rounded corners=1ex,minimum width=3ex,minimum height=3ex]{b};
  \end{tikzpicture}

    \caption{ (a) Schematic representation of the simulated dendritic structures grown on the Li electrode and the corresponding total $^7$Li NMR spectrum, showing the separate contributions from the bulk electrode and the dendrites. Dendrites and spectrum were obtained for a crystalline hexagonal surface with 2~\% density of nucleation sites. (b) Dendrite contribution to the $^7$Li NMR spectrum for a needle-like structure and a mossy-like structure.}
    \label{fig:NMR_scheme}
\end{figure}

NMR spectra were calculated for all dendrite geometries resulting from the different initial surfaces. This characterization technique allows for a global analysis of the geometry. 
Fig.~\ref{fig:NMR_scheme}a shows a scheme of the dendrites on top of the electrode and the total spectrum obtained from a hexagonal crystalline surface with 2~\% density of nucleation sites. The spectrum is comprised of both the dendrite signal and the bulk (i.e. the electrode) contribution; the latter representing the larger portion of the electrode upon which the dendrites grow. The NMR chemical shift scale is referenced to the bulk signal, which is defined as $0\text{ ppm}$; consequently, the scale is expressed in terms of the relative shift, $\Delta\delta$. 

A typical spectrum is comprised of both the dendrite signal and the bulk
contribution; the latter representing the electrode, upon which
the dendrites grow. The NMR chemical shift scale is referenced to the bulk
signal, which is defined as $0\text{ ppm}$; consequently, the scale is
expressed in terms of the relative shift, $\Delta\delta$.

Our spectral analysis takes advantage of the main benefit of the procedure
for calculating the NMR spectra, which is that it provides separate signals for the
dendrites and the bulk contributions. Fig.~\ref{fig:NMR_scheme}b compares
the spectra of two markedly different dendritic structures, selected after
our previously defined parameter ($AR=2$) that allows their distinction between mossy- and
needle-like. These two structures contain the same number of atoms. The spectral position (ppm) of
the dendrite signal correlates closely with its morphological characteristics~\cite{Maldonado2024},
and the lineshape of the spectrum can provide complementary information~\cite{Chang2015}.
In particular, the needle-like dendrite signal exhibits its peak at higher chemical
shifts, namely 2.09 ppm higher than the mossy-like morphology, due to its more pronounced
vertical orientation. For each spectrum, $f(\omega)$, where $\omega$ is the frequency, we
also calculated the first ($M_1$), second ($M_2$), and third spectral moments ($M_3$),
with the $n^{th}$ moment defined as:
\begin{equation}
M_n =
\dfrac{\displaystyle \int (\omega-\omega_o)^n f(\omega)\,d\omega}
{\displaystyle \int f(\omega)\,d\omega}.
\label{eq:Mnth}
\end{equation}

\begin{figure}[h!]
\centering
\begin{tikzpicture}
  \path node(A){\includegraphics[width=17cm]{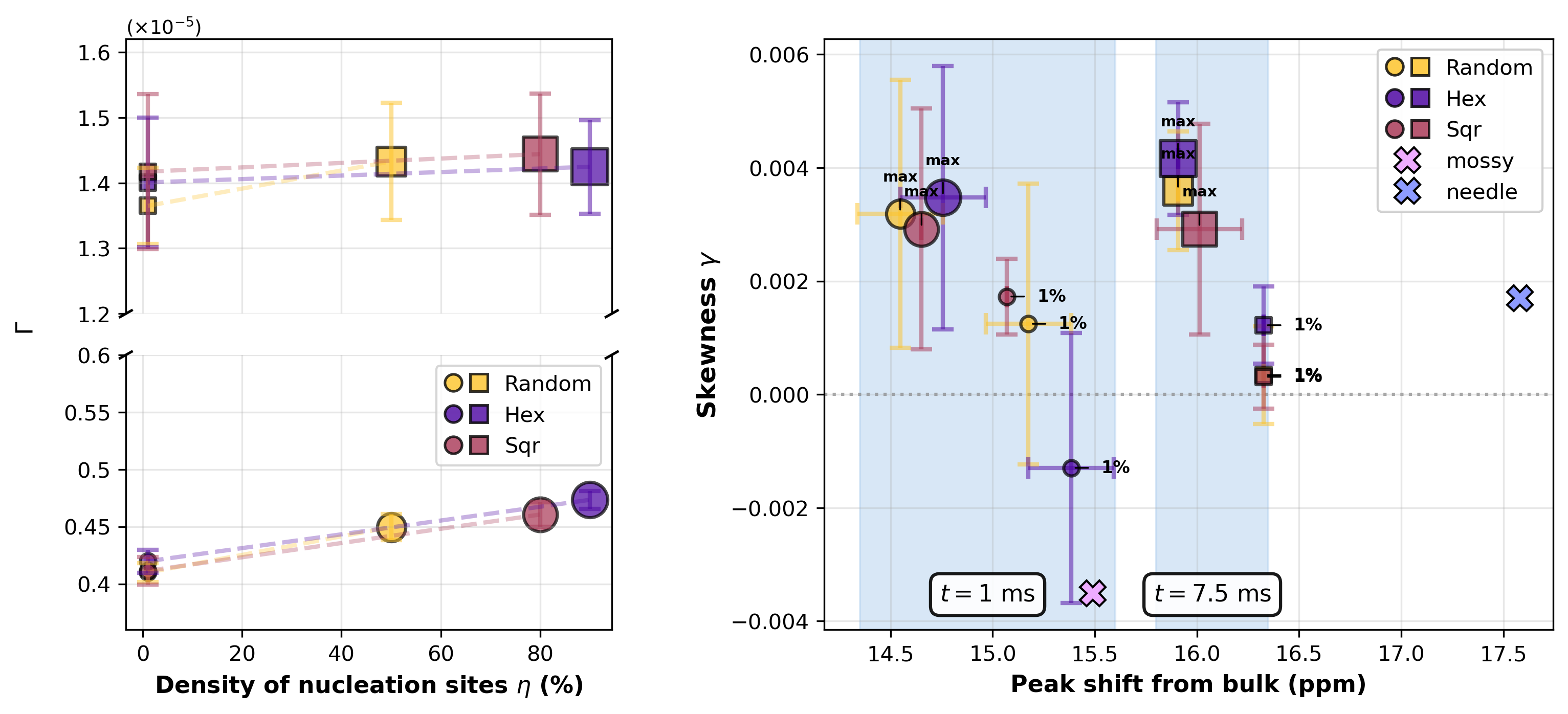}};
  \path(A.north east) ++(-16.7,-0.1) node(a)[fill=white,draw,rectangle,rounded corners=1ex,minimum width=3ex,minimum height=3ex]{a};
  \path(A.north east) ++(-9.6,-0.1) node(b)[fill=white,draw,rectangle,rounded corners=1ex,minimum width=3ex,minimum height=3ex]{b};
    
  \end{tikzpicture}

    \caption{NMR analysis results of disordered (yellow), crystalline hexagonal (violet) and crystalline square (pink) surfaces at minimum (1\%) and maximum nucleation-site density, for simulation times 1~ms (circles) and 7.5~ms (squares). (a) $\Gamma$ vs  nucleation-site density and (b) Skewness values $\gamma$ vs peak shift from bulk. In all cases, the small dots represent the minimum nucleation-site density (1\% for all types of surfaces) and the large dots represent the maximum nucleation-site density (93\% for the hexagonal lattice, 81\% for the square one, and 50\% for the disordered surface).}
    \label{fig:NMR_analysis}
\end{figure}

Here, $\omega_o$ is the frequency at the maximum of the spectrum~\cite{Abragam}. The first
moment is called the center of gravity of the spectrum, while the second moment indicates the
variance in the spectrum with respect to $M_1$. In this work, the second spectral
moment provides a measure of the susceptibility-induced field distribution sampled
by the lithium nuclei. Meanwhile, the third spectral moment quantifies the asymmetry
of the spectrum \cite{Zobov}. A skewness coefficient, $\gamma$, can also be calculated
by normalizing $M_3$ by the cube of the standard deviation,
$\gamma = \frac{M_3}{M_2^{{3/2}}}$~\cite{Joanes1998}. In susceptibility-induced shifts, the skewness reflects the asymmetry of the local magnetic field distribution experienced by the lithium nuclei. A symmetric distribution of local fields is characterized by a skewness near zero ($\gamma \simeq 0$). Conversely, when specific regions induce unusually strong field perturbations on one side of the spectrum, the distribution deviates from symmetry, leading to a non-zero skewness ($\gamma \neq 0$). A positive skewness ($\gamma > 0$) reflects an asymmetric tail extending toward higher ppm values, while a negative skewness ($\gamma < 0$) reflects one extending toward lower ppm values. The extreme mossy-like and needle-like morphologies exhibit similar second moment $M_2$ values, and very distinguishable skewness $\gamma$ ones (Fig. \ref{fig:NMR_analysis}b). The differences in the relative weight of the low- and high-frequency tails shift the balance of the field distribution, resulting in negative skewness for the mossy-like dendrite and positive skewness for the needle-like one. Therefore, this parameter provides information that is complementary to both the peak position and the second spectral moment, being sensitive to changes in the shape of the field distribution generated by the dendrite geometry.

Spectral analysis was performed at two simulation times (1 ms and 7.5 ms) for crystalline and disordered surfaces under both minimum (1\%) and maximum nucleation-site density. As with the previous discussions, maximum density is defined relative to each electrode configuration. In order to quantify dendritic content across configurations, we calculated the ratio of spectral areas of dendrites, $S_\text{dendrites}$ with respect to the bulk, $S_{\text{bulk}}$. To enable direct comparison, all dendrite spectral areas were normalized by the geometric area of their respective electrodes, $A_\text{base}$, thereby correcting for variations in box size. We named this measure $\Gamma$, thus defined as follows: 
\begin{equation}
\Gamma = \frac{S_{\text{dendrites}}}{S_{\text{bulk}}\;A_{\text{base}}}
\label{eq:Arel}
\end{equation}

As shown in Fig. \ref{fig:NMR_analysis}a, the values of $\Gamma$ show a tiny increase for all surfaces with nucleation-site density at simulation time 1~ms (circles), and remain remarkably similar across different surfaces and nucleation-site densities at 7.5~ms (squares). We attribute this behavior to the regime limited by mass transport governing the MD simulations. Under these conditions, the amount of deposited Li is dictated primarily by mass transport rather than surface morphology, which explains the similar spectral area contributions observed across all systems at the final simulation time.

When computing second moments, $M_2$, for each surface, we found them to fall within a narrow range, from 203~ppm$^2$ to 205.5~ppm$^2$, for both simulation times. At simulation time 1~ms, a slight dependence on nucleation-site density was observed (see Figs.~S5 and S6 in the Supporting Information). This indicates that $M_2$ is more sensitive to the initial nucleation-site density during the early stages of the simulation. In contrast, at later times, the overall variance converges regardless of morphology, making the different morphologies increasingly difficult to distinguish.

Fig. \ref{fig:NMR_analysis}b displays the skewness $\gamma$ values vs. the peak shift of the dendrite contribution, relative to the bulk signal, for all surfaces presented in Fig. \ref{fig:NMR_analysis}a, as well as for the mossy-like and needle-like morphologies. All peak shifts were calculated relative to their maxima. The skewness coefficient $\gamma$ serves as a measure of the asymmetry introduced by the spectral tails, and its behavior across the different surfaces shows a systematic dependence on density of nucleation sites: the lowest density values yield the lowest skewness values, while the highest density consistently produces the highest ones. Additionally, the spread of the skewness values, which quantifies the variability among the surfaces, shows a dependence on simulation time, with greater dispersion at 7.5~ms than at 1~ms. The minimum $\gamma$ value corresponds to mossy-like dendrites, and the hexagonal surface at the lowest density exhibits $\gamma$ values that, although slightly higher on average, fall within its own error range.
As previously discussed, the magnitude of the skewness deviation from zero reflects the strength of local field perturbations. At high nucleation-site density, dendrites experience strong competitive growth, where only a few structures prevail and become substantially larger than the rest. These larger dendrites generate stronger magnetic field perturbations, increasing the contribution of the spectral tails and, consequently, the skewness. This is consistent with the needle-like dendrite having a $\gamma$ value that lies between those of the surfaces with minimum and maximum nucleation-site densities, since it is a single dendrite with all 200 atoms. Additionally, the skewness was also computed for dendrites grown on the half-covered surfaces, yielding the highest average value of 0.0049 across the four replicas.
In terms of the peak shifts, a clear trend is observed for both simulation times, in which surfaces with lower densities of nucleation sites exhibit larger peak shifts than those with higher density of nucleation sites. This behavior is consistent with the previous findings reported by Maldonado-Ochoa et al.~\cite{Maldonado2024}, where tall structures in low nucleation-site density generate local magnetic field perturbations that shift the NMR signal toward higher frequencies. At a simulation time of 1~ms, the peak shifts exhibit a difference of 0.8~ppm between structures, whereas at 7.5~ms this difference is reduced to 0.4~ppm and the fluctuation only stays on the square crystalline surface with maximum nucleation-site density. 

These results show that the peak position and skewness characterize different aspects of the susceptibility-induced field distribution. The peak shift reflects the average field perturbation, and the skewness captures asymmetries associated with the relative weight of the spectral tails. As a result, $\gamma$ provides complementary information that can distinguish dendritic morphologies even when their effective relative spectral area and second moment $M_2$ remain similar.

 \section{Conclusions}
\label{sec:conclusions}

In this work, we have computationally investigated the role of the spatial distribution of lithium nucleation sites in determining the morphology, topology and NMR spectra of the resulting dendritic deposits. By restricting the analysis to the  nucleation-site density and the surface order degree of the nucleation sites, without considering energetic or chemical effects, we found that their geometric arrangement alone has a pronounced impact on dendrite growth.

Decomposing the deposit into individual trees rooted at the nucleation sites provided a statistical description of the electrode, from which a consistent picture emerges: dendrite growth is controlled by competition between neighboring trees, analogous to trees in a forest competing for sunlight. When nucleation sites are widely separated, dendrites expand laterally with little interference, favoring compact, mossy-like morphologies. As the distance between nucleation sites decreases, their growth regions begin to overlap, and dendrites that gain an early advantage extend above their neighbors, intercepting a progressively larger fraction of the incoming Li$^+$ and screening the surrounding trees. The same mechanism accounts for both the increase in the fraction of needle-like dendrites with a given nucleation-site density and the concomitant decrease in the tree growth expectation. Disordered distributions favor competition from the earliest stages of deposition, whereas a single isolated nucleation site grows substantially while remaining mossy-like, indicating that vertical elongation is driven by competition rather than by growth alone. In addition, the graph-based analysis revealed that needle-like dendrites tend to develop deeper connectivity paths and, to a lesser extent, higher branching complexity.

A central result of this work is that the spatial distribution of nucleation sites also governs the local Li$^+$ concentration gradients that drive dendrite growth. The tallest dendrites were frequently found rooted at the edges of large nucleation-free regions, where they have preferential access to the incoming Li$^+$ flux. This effect becomes evident when only half of the electrode surface is active: the dendrite located at the boundary between the active and non-reactive regions receives Li$^+$ from the inert side, outgrows its neighbors and inclines toward the non-reactive region. Surface gaps and inactive regions should, therefore, not be regarded as passive geometrical features: the initial advantage they provide is amplified by competition, determining both which dendrite grows and in which direction.

Finally, the calculated $^7$Li NMR spectra link the simulated morphologies to an experimentally accessible observable. Needle-like dendrites shift the signal to higher ppm values, compared to mossy-like ones, and exhibit positive skewness, whereas mossy-like dendrites exhibit negative skewness. Moreover, the skewness increases with a given nucleation-site density, reflecting the stronger field perturbations generated by the few dominant dendrites that emerge from competitive growth. The combined analysis of peak position and skewness is a non-invasive strategy for distinguishing dendritic morphologies. Extending this framework to interfacial energetics, kinetically controlled deposition regimes and patterned surfaces represent an interesting direction for future work.

\section*{CRediT authorship contribution statement}

\textbf{Paula V. Saravia:} Investigation, Software, Formal analysis, Visualization, Writing -- original draft, Writing -- review \& editing.
\textbf{Muriel Zampieri:} Investigation, Software, Formal analysis, Visualization, Writing -- original draft, Writing -- review \& editing.
\textbf{Ezequiel P. M. Leiva:} Conceptualization, Methodology, Writing -- review \& editing, Funding acquisition.
\textbf{Guillermina L. Luque:} Supervision, Writing -- review \& editing, Funding acquisition.
\textbf{Andrea Calder\'on:} Conceptualization, Supervision, Writing -- review \& editing, Funding acquisition.
\textbf{Fabián Vaca Ch\'avez:} Conceptualization, Methodology, Formal analysis, Supervision, Writing -- original draft, Writing -- review \& editing, Funding acquisition.
\textbf{S. Alexis Paz:} Conceptualization, Methodology, Software, Formal analysis, Visualization, Supervision, Writing -- original draft, Writing -- review \& editing, Funding acquisition.

\section*{Acknowledgement}
\begingroup
\setlength{\emergencystretch}{3em}
This work used computational resources provided by UNC Supercómputo (CCAD), Universidad Nacional de Córdoba, Argentina, within the framework of the Programa Sistema Nacional de Infraestructuras de Investigación Científico-Tecnológica (SNIICTs), República Argentina.
P. V. S.  and M. Z. acknowledge their Ph.D. fellowships from CONICET. We acknowledge financial support from CONICET (28720210101190CO,
11220200102306CO, 1220200101189CO), Agencia Nacional de Promoción Científica y
Tecnológica (PICT-2017-0621, 2020-SERIEA-03689) and SeCyT UNC (33820230100282CB, 33620180100980CB). 
We also acknowledge financial support from the bilateral cooperation between DST (India) and MinCyT (RESOL-2023-850-APNMCT).
\par
\endgroup

\section*{Declaration of generative AI and AI-assisted technologies in the manuscript preparation process}

During the preparation of this work, the authors used ChatGPT (OpenAI) in order to improve the language and readability of the manuscript. After using this tool, the authors reviewed and edited the content as needed and take full responsibility for the content of the published article.

\bibliography{short}
\bibliographystyle{elsarticle-num-nodoi}
 
\end{document}